# Crystal Topology as a Prior for Generative Materials Design

Rundong Yao[1,2†], Hang Xiao[1,2†], Yan Chen[3], Xiaobin Deng[1], Yujie Ke[1], Xi Chen[1], Lei Wang[4,5,6*] and Siqi Shi[7,8*]

[1]Wu Jieh Yee School of Interdisciplinary Studies, Lingnan University, Tuen Mun, Hong Kong SAR, China

[2]Lingnan University Shenzhen Research Institute, Shenzhen, China

[3]Laboratory for Multiscale Mechanics and Medical Science, SV LAB, School of Aerospace, Xi’an Jiaotong University, Xi’an 710049, China

[4]National Laboratory of Solid State Microstructures, School of Physics, Nanjing University, Nanjing 210093, China

[5]Collaborative Innovation Center of Advanced Microstructures, Nanjing University, Nanjing 210093, China

[6]Jiangsu Physical Science Research Center, Nanjing 210093, China

[7]State Key Laboratory of Materials for Advanced Nuclear Energy & School of Materials Science and Engineering, Shanghai University, Shanghai 200444, China

[8]Materials Genome Institute, Shanghai University, Shanghai 200444, China

† These authors contributed equally.

* Correspondence to Lei Wang (leiwang@nju.edu.cn) and Siqi Shi (sqshi@shu.edu.cn).

## Abstract

The network of contacts between atoms shapes a crystal’s stability and properties. Known crystals record such networks, yet most generative models have to infer them while placing atoms. Here we turn these coordination networks into an explicit prior. We introduce symSLICES, an encoding that compresses them by crystallographic symmetry without losing any connection. To let models read this encoding, we extend self-attention to handle multiple periodic contacts per atom pair. Without element labels, a network becomes a topology template, around which our diffusion model CryWeave generates elements and geometry. Trained only on MP20, CryWeave yields 33.40% stable or metastable, unique and novel crystals, the highest on LeMat-GenBench among open-source models without reinforcement learning. Choosing templates from crystals near a target bandgap or bulk modulus steers generation without fine-tuning and outperforms property-fine-tuned MatterGen. Templates also improve Chemeleon2 and MatterGen. Crystal databases thus become libraries of reusable coordination networks for inverse design.

# Introduction

Progress in generative materials design depends on both the development of crystal representations and the ability of generative models to exploit the structural knowledge encoded within them[1]. Recent advances in diffusion, flow-based and autoregressive models have opened up new avenues for exploring the vast chemical space of inorganic materials[2–7]. MatterGen, for example, jointly generates atomic species, coordinates and lattice parameters and can be conditioned on crystal symmetry or target properties[8]. A fundamental consideration in crystal design is that each atom must have a chemically favourable coordination environment, and these local environments must connect consistently throughout the periodic lattice[9–11]. The coordination networks of known crystals thus provide a natural source of prior knowledge for the design of new materials[12]. Using this knowledge poses two problems, one in crystallography and one in machine learning. The network has to be encoded compactly without losing any connection, and a generative model has to be able to read the encoding.

Crystal graph convolutional neural networks (CGCNNs) were a milestone in property prediction, because they learned directly from the connections between atoms[13]. They describe each connection by its length and do not record which periodic image of the neighbour it reaches. This is sufficient when the structure is already known, but design also requires a way back from the representation to the crystal. Inspired by the success of SMILES strings for molecules[14], we previously introduced SLICES, an invertible string representation of crystals that encodes atomic species and periodic connectivity[15]. An integer lattice translation on each edge identifies the periodic image of the neighbouring site. Although SLICES contains neither atomic coordinates nor lattice parameters, we showed that the three-dimensional structures of most crystals in the MP20 dataset[2] could be reconstructed from their SLICES strings[15]. The same strings also support property prediction. Across three tasks, language models trained on SLICES performed comparably to models trained on crystallographic information files (CIFs) that list the coordinates of every atom[16].

The original SLICES representation, however, can give rise to long sequences because it enumerates every site and edge in the unit cell, while making little use of the underlying crystallographic symmetry[15,17]. In subsequent work, we introduced SLICES-PLUS, which explicitly encodes space-group operations to improve control over the symmetry of generated crystals but retains the full list of sites and edges[18]. Sequence length and the treatment of symmetry are intimately related. Just as crystallographic symmetry reduces the description of atomic positions to an asymmetric unit, it can also reduce the description of periodic connectivity to a set of symmetry-inequivalent connections. Several generative models already apply this reduction to atomic sites[19–21]. Connections are harder to reduce, because a symmetry operation can send the two ends of an edge into different unit cells. The lattice translation on the edge then has to be transformed as well, or the network cannot be recovered.

Here we introduce symSLICES, a crystal representation that solves this problem and achieves lossless compression of periodic graphs with lattice-translation labels. Starting from the description of atomic sites by the space group and occupied Wyckoff positions[19–21], it applies the same symmetry reduction to the connections between sites. A single representative is retained for each set of symmetry-equivalent sites and each set of symmetry-equivalent edges. Every representative edge keeps its lattice translation, which identifies the periodic image it reaches. Applying the space-group operations to these representatives restores the complete network, as we prove in Supplementary Note A. To examine how much of the crystal geometry can be inferred from this compact representation, we trained a diffusion decoder on element-labelled symSLICES strings. It generates atomic coordinates and lattice parameters directly, without the structural optimisation required by our earlier reconstruction of SLICES strings[15]. It also handles layered and molecular crystals, which the earlier method could not. With a single attempt per crystal, it reproduced 93.38% of the reference structures in the complete MP20 test set[2,22], compared with 84.66% of the full MP20 dataset for the earlier method[15].

A long-standing strategy in materials discovery is to explore new chemical compositions within known crystal structure types[23,24]. This strategy draws on the fact that a single coordination network can accommodate different chemistries. In the olivine family $LiMPO_4$, for example, replacing Fe with Mn or Co changes the lattice parameters and the local geometry of the $MO_6$ octahedra while preserving the olivine framework[25]. This principle has also inspired generative approaches that explore different atomic species and cell volumes within a known framework[26]. Fixing the fractional coordinates and cell shape of the parent crystal, however, limits the extent to which the geometry can adapt to changes in chemistry. Periodic connectivity offers a more flexible description of what these crystals have in common. It specifies which sites are connected and through which periodic images, while leaving bond lengths, bond angles and lattice parameters free to vary. By removing the element labels from symSLICES, we can therefore turn known crystals into reusable topology templates.

In joint diffusion models, the coordination network of a crystal typically emerges as its atomic coordinates and lattice parameters are generated[3,8,27]. Early in the denoising process, the atomic coordinates are dominated by noise and carry little information about local coordination. Crystalite incorporates pairwise geometry into self-attention, but computes this geometry from the current noisy coordinates and considers only the nearest periodic image of each neighbour[27]. A topology template provides the complete coordination network from the first denoising step, when the coordinates are still random. Previous work has shown how graph connectivity can inform attention between nodes[28] and how periodic edge labels can modulate equivariant message passing in crystals[29]. In a crystal, a site can be coordinated to several periodic images of the same neighbouring site, whereas each attention head in a standard Transformer assigns a single weight to an ordered pair of sites[30]. To allow all these contacts to contribute to a single attention weight, we introduce a topology enhancement module (TEM). For each pair of sites, TEM sums the embeddings of the lattice translations associated with their contacts and adds a learned embedding of the number of contacts. The resulting pair feature and the symmetry equivalence of the two sites contribute separate biases to self-attention at every layer.

To demonstrate the use of symSLICES in generative materials design, we incorporate TEM into a diffusion Transformer[31] to develop CryWeave. Trained on MP20 alone, CryWeave generates stable or metastable, unique and novel crystals in 33.40% of sampling attempts, the highest yield reported on LeMat-GenBench[32] among open-source models without reinforcement learning. Controlled ablations show that specifying which sites are connected improves generation yield over symmetry information alone, and that identifying the periodic image of each neighbour improves it further. By drawing topology templates from crystals with bandgaps or bulk moduli close to a desired value, we can steer generation towards that value without property-specific fine-tuning. The same topology templates also improve generation in other architectures, such as Chemeleon2[33] and MatterGen[8]. Crystal databases can thus serve both as sources of training data and as libraries of reusable coordination networks for inverse materials design.

# Results

## A symmetry-reduced representation of crystal topology

A crystal’s coordination network extends across unit-cell boundaries. SLICES identifies the periodic image of each neighbouring site by recording an integer lattice translation on each edge[15]. It lists every site and every edge in the cell, although symmetry makes many of them equivalent. The space group and occupied Wyckoff positions describe how atomic sites repeat throughout a crystal but generally do not determine which sites are connected. Once a connection is specified, however, the space group determines all its symmetry equivalents. We therefore apply the idea of the crystallographic asymmetric unit to these connections as well as to the atomic sites. symSLICES keeps only one representative from each set of equivalent sites and each set of equivalent edges. In crystallography, such a set is called an orbit (Fig. 1).

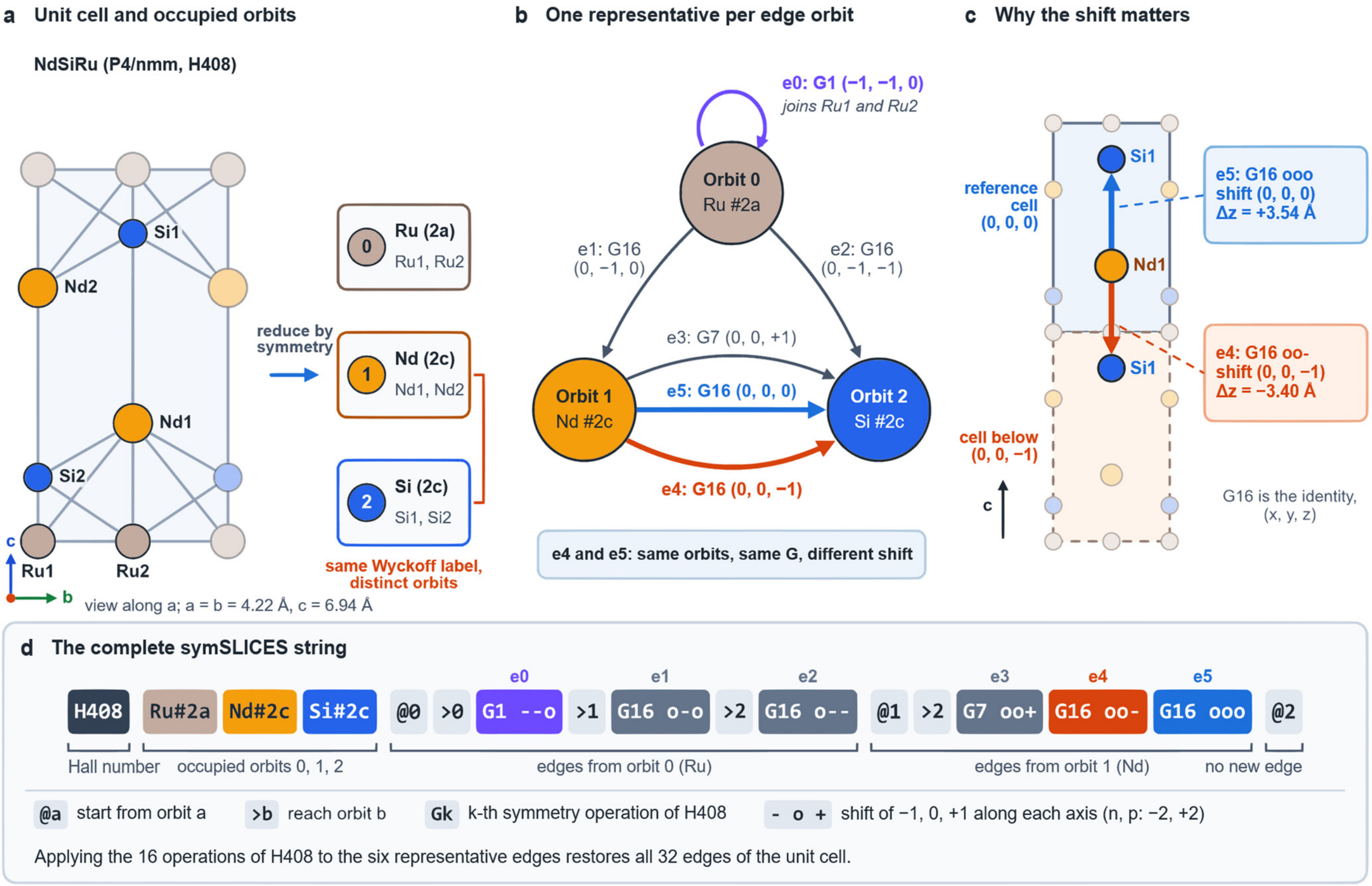

**Fig. 1 | Symmetry-compressed encoding of the NdSiRu periodic graph with symSLICES.** a, Unit cell of NdSiRu (space group P4/nmm, Hall number 408) viewed along $a$, with Ru in brown, Nd in orange and Si in blue. Grey lines are edges of the periodic graph and faded circles are periodic images. Symmetry reduces the six sites to three occupied orbits, indexed 0 to 2. Nd and Si occupy separate orbits that share the Wyckoff label 2c. b, Quotient graph of the orbits. Each arrow is the representative of one edge orbit ($e_0$ to $e_5$), labelled with its relative symmetry operation (G1, G7 or G16; Supplementary Table 1) and its integer lattice translation, or shift. The loop $e_0$ joins two distinct Ru sites in orbit 0: G1 maps Ru1 onto Ru2, and the shift selects its periodic image. c, Two Nd–Si edges that share the operation G16, the identity, and differ only in shift. The blue arrow ($e_5$) reaches Si in the reference cell and the red arrow ($e_4$) reaches the image of the same Si site one cell further along $-c$. $\Delta z$ is the displacement along $c$. d, The complete symSLICES string, with each edge record coloured as in b. The tokens give, in order, the Hall number, the occupied orbits and the representative edges grouped by the orbit from which they start. Together, the six representative edges and the 16 space-group operations restore all 32 edges of the unit cell.

The six sites in the unit cell of NdSiRu illustrate the construction. Ru occupies one 2a orbit, and Nd and Si each occupy a separate 2c orbit (Fig. 1a). The two 2c orbits share a Wyckoff label and are distinguished by their orbit indices. The 32 periodic edges fall into six orbits (Fig. 1b). The symSLICES string (Fig. 1d) begins with the Hall number (H408), which specifies the space group and the choice of axes and origin[34,35]. Each representative edge is written as $e = (a, b, g, \mathrm{s})$. It runs from the representative site of orbit $a$ to a site of orbit $b$, which can be the same orbit. The relative symmetry operation $g$ selects the target site in orbit $b$. The integer lattice vector $s$ selects its periodic image.

The compression is lossless. If the edge set is closed under the space group, each edge belongs to exactly one symmetry orbit. Let $E$ denote the set of translation-labelled edges in the primitive cell and $H$ the space group modulo lattice translations. For a set $\mathcal{R}$ containing exactly one representative per edge orbit, $E$ is the union of these non-overlapping orbits,

$$E = \bigcup_{e \in \mathcal{R}} H \cdot e. \tag{1}$$

Here $H \cdot e$ is the orbit obtained by applying each symmetry operation to both endpoints of $e$. Applying Equation (1) to the six representatives in NdSiRu restores all 32 edges in the unit cell. A symSLICES string can therefore be converted back into a SLICES string of the same periodic graph (Supplementary Note A).

Two Nd–Si edges in Fig. 1b show why symmetry reduction has to keep the translation. Both lead to the Si orbit through the same relative operation, the identity G16. Their translation labels in SLICES[15] are ooo and oo- (Supplementary Note A). Edge $e_5$ reaches the Si site in the reference cell, and $e_4$ reaches its image one cell further along $-c$ (Fig. 1c). Without the translation, these two distinct neighbours would have identical edge records.

The translations also fix how the network repeats through the crystal. In Fig. 1c, the two edges link a Si site, through Nd, to its own image in the cell below. The two steps span 3.54 Å and 3.40 Å along $c$, and together they make up the lattice parameter $c$ (6.94 Å). More generally, consider a path $P$ from a site to any periodic image of that site (Supplementary Note A). Summing the displacements along path $P$ cancels the fractional coordinates $f_i$ and leaves only the signed edge translations $s_e$, which add up to an integer lattice vector $n_P$,

$$\sum_{e \in P} (f_j - f_i + s_e) = \sum_{e \in P} s_e = n_P \in \mathbb{Z}^3. \tag{2}$$

In Fig. 1c, following $e_5$ in reverse and then $e_4$ gives $n_P = s_4 - s_5 = (0, 0, -1)$ by Equation (2). As long as the connections are preserved, this path spans one lattice period along $-c$ even as the length of that period changes.

In NdSiRu, symmetry does not fix the positions of the Nd and Si atoms along $c$. The Nd–Si distances can therefore vary over a range without changing the periodic graph. With element labels, we can test how accurately the geometry can be reconstructed from symSLICES. Without them, symSLICES becomes a topology template that can host other compositions.

## Decoding crystal geometry from symSLICES

We first asked how much of a crystal's geometry is determined once its elements and periodic connectivity are known. To answer this, we built a decoder that converts symSLICES strings with element labels into atomic coordinates and a lattice. Conventional crystal structure prediction infers the atomic arrangement and lattice from the chemical composition alone[3,27]. Our decoder additionally receives the element at each site and the periodic images to which each site is bonded. Its backbone was initialised from the composition-conditioned Crystalite model and fine-tuned on the MP20 training set. During inference, the elements and edges are held fixed while the decoder jointly denoises the fractional coordinates and the lattice.

With a single decoding attempt per input, 93.38% of the 9,045 crystals in the MP20 test set matched their reference structures before relaxation (Table 1). The mean normalised RMSD among matched structures was 0.0328. The decoder received no bond lengths, bond angles or cell dimensions. It inferred all of them from the elements, the symmetry and the periodic connectivity.

**Table 1 | Single-sample reconstruction of MP20 test structures.**

| Model | MR (%) ↑ | Normalised RMSD ↓ |
| --- | --- | --- |
| *Input: chemical composition* | | |
| CDVAE[2] | 33.90 | 0.1045 |
| DiffCSP[3] | 51.49 | 0.0631 |
| FlowMM[5] | 61.39 | 0.0566 |
| CrystalFlow[62] | 62.02 | 0.0710 |
| KLDM[63] | 65.83 | 0.0517 |
| OMatG[64] | 63.75 | 0.0720 |
| Crystalite[27] | 66.09 | 0.0337 |
| *Input: symSLICES (elements, symmetry and periodic graph)* | | |
| CryWeave topology decoder | 93.38 | 0.0328 |

The models in the upper group receive only a chemical composition. Our decoder additionally receives the element at each site, the site symmetry and the periodic graph, all encoded in symSLICES. The comparison shows how much geometric information this input carries and does not rank the models on crystal structure prediction. MR, match rate; RMSD, root-mean-square displacement. Comparator values are taken from Table 1 of ref. 27. Normalised RMSD is averaged over matched structures.

Reconstruction was most reliable when the periodic graph formed a single connected network, as it does for 97.4% of the test crystals. For these crystals the match rate was 94.21%. It was 62.76% for the remaining 239, whose graphs split into disconnected components, as in layered or molecular crystals[36]. In such cases the edges fix the neighbours within each component but not the placement of one component relative to another. Periodic edges therefore determine geometry by linking each coordination environment to the next throughout the crystal. The decoder also extends our earlier reconstruction of SLICES strings, which was rule-based and relied on structural optimisation with a force field and an interatomic potential. That method matched 84.66% of the full MP20 dataset under the same tolerances, mainly because it could not process disconnected crystals or elements heavier than radon[15]. The new decoder covers these crystals as well and needs no relaxation. These results suggested that the same network, stripped of its element labels, could serve as a scaffold for generating crystals with new compositions.

## Topology-guided crystal diffusion with CryWeave

In joint diffusion models, the coordination network of a crystal has to be discovered while the crystal is being built. At the start of sampling, the coordinates are pure noise, and interatomic distances give little indication of which sites will become neighbours. CryWeave reverses this order, so that the network comes first (Fig. 2a). It starts from the coordination network of a known crystal, supplied as an element-free topology template. It then generates the elements, coordinates and lattice around this network. The template specifies which sites are bonded and, through the integer translation on each edge, in which cell each neighbour lies. It is noise-free and available at every denoising step. From the first step, the model therefore searches for the elements, bond lengths and cell that suit a given network, rather than for the network itself.

The template acts through a topology enhancement module (TEM), which makes self-attention follow the periodic graph (Fig. 2b). In models such as Crystalite, pair features are computed from the current noisy coordinates and describe each pair of sites by its nearest periodic image[27]. TEM instead reads the periodic edges between each pair, their integer translations and whether the two sites belong to the same occupied orbit. It can thus represent a site that is bonded to several images of the same neighbour, which a nearest-image description cannot (Fig. 2c). To capture multiple contacts in a single attention score, TEM sums the embeddings of their lattice translations and adds an embedding of the contact count. Periodic connectivity and shared orbit membership contribute separate additive biases to the attention scores at every layer. In the 350,000-step model, the attention weight from site $i$ to site $j$ in each head is

$$\alpha_{ij} \propto \exp\left(\frac{Q_i K_j^\top}{\sqrt{d_h}}\right) \exp\left(b_{ij,\text{topo}} + b_{ij,\text{orbit}}\right). \tag{3}$$

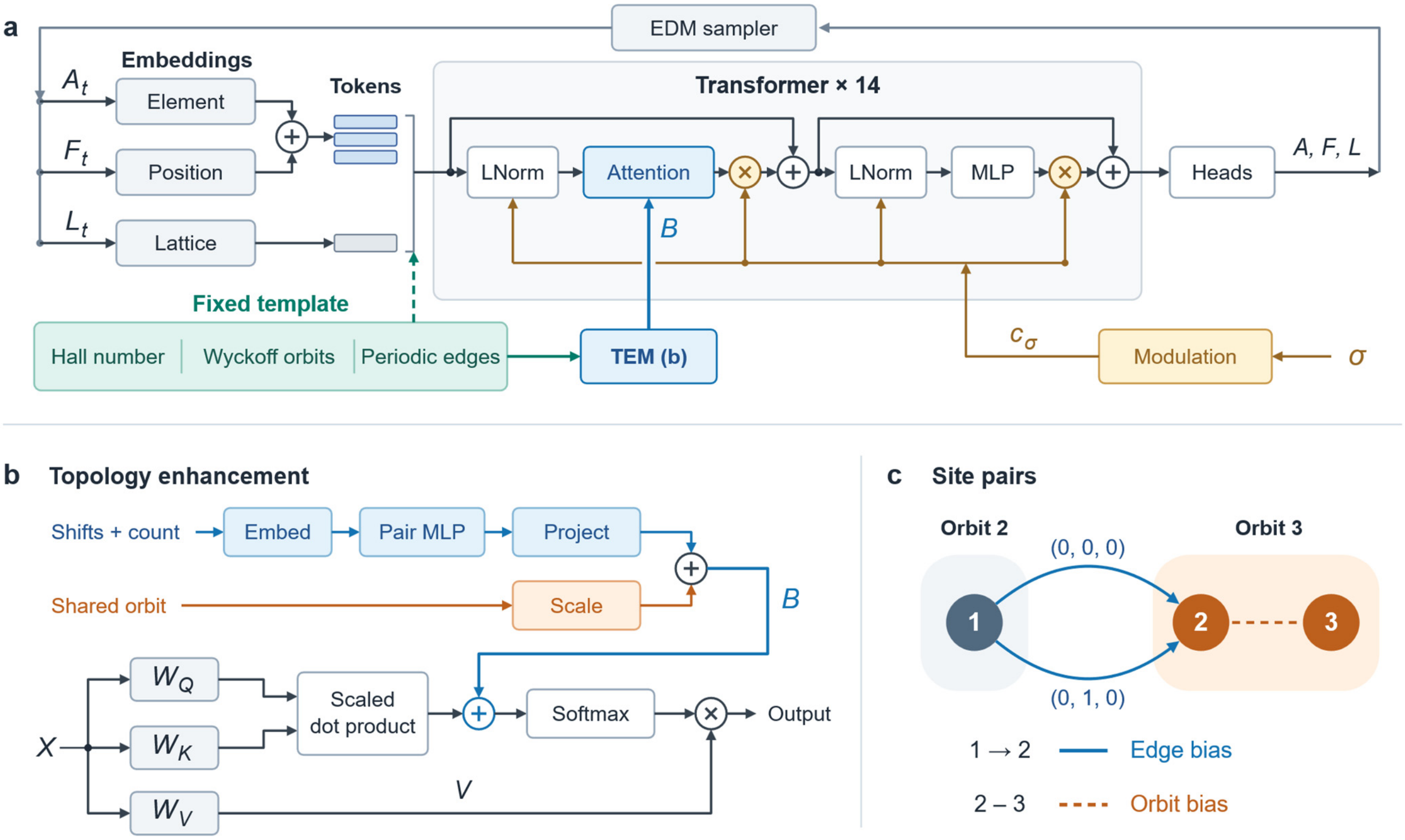

**Fig. 2 | Topology-template-guided crystal generation with CryWeave.** a, Model architecture. At each denoising step $t$, the noisy element representations ($A_t$), fractional coordinates ($F_t$) and lattice ($L_t$) are embedded as site and lattice tokens and passed through a 14-layer diffusion Transformer conditioned on the noise level $\sigma$. The output heads predict the denoised $A$, $F$ and $L$, which the EDM sampler uses for the next step. The element-free template, which comprises the Hall number, Wyckoff orbits and periodic edges, stays fixed throughout sampling. It enters through the tokens (dashed green line) and through a bias $B$ on the attention scores of every layer (blue arrow). b, Topology enhancement module (TEM). For each pair of sites, the integer translations (shifts) and the number of edges between them are embedded and projected to one bias per attention head (blue path). A second learned bias marks pairs of sites in the same occupied orbit (orange path). The two biases are added to the query–key scores before the softmax. c, Example of the two biases. Sites 1 and 2 are connected through two periodic images, with translations (0, 0, 0) and (0, 1, 0), and receive the edge bias. Sites 2 and 3 belong to the same orbit but share no edge and receive only the orbit bias. Site indices start at 0. $c_\sigma$, conditioning signal computed from $\sigma$; $X$, input tokens; $W_Q$, $W_K$ and $W_V$, query, key and value projections; $V$, value vectors; LNorm, layer normalisation; MLP, multilayer perceptron; EDM, the diffusion framework of ref. 48.

In Equation (3), each bias multiplies the attention weight, before normalisation, by a factor that does not depend on the noisy coordinates. In Fig. 2c, both periodic images of site 2 contribute to the same attention weight $\alpha_{12}$. Sites that are neighbours in the source crystal therefore attend to one another even when their noisy coordinates place them far apart. Each site token also carries the Hall number, the site's Wyckoff type and its incident edges. Apart from TEM, CryWeave follows Crystalite in its Transformer backbone and element encoding[27]. The controlled ablations described below isolate the contribution of the template itself.

Generation starts from random element representations, fractional coordinates and lattice parameters. At each step, the model reads the current crystal together with the fixed template and predicts the denoised state of all three variables. The sampler then uses these predictions for a joint update. Fractional coordinates evolve in an unwrapped space, so atoms can cross cell boundaries continuously, and are wrapped back into the cell at the end. Because the template acts as an attention bias rather than a hard constraint, the model can keep the input network or form new bonds where the emerging chemistry favours them.

## Generating stable, novel crystals from topology templates

We assessed how often a template yields a crystal that is unique, novel and either strictly stable (SUN) or metastable (MSUN). Each of the five panels in Table 2 comprised 2,500 templates drawn from the MP20 training set. The 350,000-step CryWeave model generated one candidate per template in each of two runs per panel, and the two yields were averaged. Candidates were pre-relaxed for 200 steps with the NequIP potential[37,38], following the protocol of Crystalite[27], and evaluated with LeMat-GenBench[32]. Averaged over the five panels, 33.40% of candidates were SUN or MSUN (s.d. 0.56 percentage points; Table 2). On the same benchmark, the corresponding yields are 28.84% for CrystalREPA[39], the best open-source model without reinforcement learning at the time of writing, and 24.84% for Crystalite[27]. The advantage comes from combining stability with novelty. OMatG-FC[26], for example, has the largest fraction of strictly stable candidates in Table 2 (11.68%), but only 28.88% of its samples are novel, compared with 59.96% for CryWeave. CrystalREPA aligns its internal representations with those of an interatomic potential pretrained on large external datasets. It therefore draws on structural and energetic information beyond MP20[39], whereas CryWeave is trained and conditioned on MP20 alone. The advantage over Crystalite also holds at equal training length. After 200,000 steps, the combined yield was 30.64% for CryWeave and 21.24% for Crystalite trained from scratch (Fig. 3a and Supplementary Note C).

**Table 2 | De novo generation on MP20 by CryWeave and selected LeMat-GenBench models[32].**

| Model | Generation metrics (%) | | | | | | | | Energy and displacement | |
| --- | --- | --- | --- | --- | --- | --- | --- | --- | --- | --- |
| | **Valid** | **Unique** | **Novel** | **S** | **MS** | **SUN** | **MSUN** | **SUN + MSUN** | **Mean energy above hull (eV/atom)** | **Relaxation RMSD (Å)** |
| *With pre-relaxation* | | | | | | | | | | |
| CrystalREPA (DPA-3.1-3M)[39] | 97.28 | 96.56 | 58.68 | 2.96 | 60.96 | 0.44 | 28.40 | 28.84 | 0.0896 | 0.1984 |
| Crystalite[27] | 97.20 | 95.76 | 53.24 | 5.68 | 59.24 | 1.20 | 23.64 | 24.84 | 0.0890 | 0.1262 |
| OMatG[64] | 96.37 | 95.18 | 51.22 | 6.82 | 55.35 | 0.65 | 19.22 | 19.88 | 0.0938 | 0.0878 |
| OMatG-FC[26] | 97.20 | 92.76 | 28.88 | 11.68 | 65.72 | 1.44 | 13.24 | 14.68 | 0.0679 | 0.0637 |
| WyFormer-DFT[20] | 95.24 | 94.96 | 66.40 | 1.52 | 27.56 | 0.28 | 8.32 | 8.60 | 0.2625 | 0.4173 |
| CryWeave | 97.04 | 96.52 | 59.96 | 5.04 | 61.24 | 2.04 | 31.36 | **33.40 ± 0.56** | 0.0909 | 0.1191[†] |
| *Without pre-relaxation* | | | | | | | | | | |
| DiffCSP[3] | 95.68 | 94.76 | 66.16 | 1.08 | 32.16 | 0.04 | 9.28 | **9.32** | 0.2645 | 0.5857 |
| DiffCSP++[19] | 95.32 | 95.08 | 62.00 | 0.68 | 27.56 | 0.16 | 5.32 | 5.48 | 0.3972 | 0.6933 |
| SymmCD[21] | 73.36 | 73.04 | 46.96 | 0.48 | 19.40 | 0.04 | 2.48 | 2.52 | 0.8579 | 0.8720 |
| ADiT[65] | 90.64 | 87.80 | 25.96 | 0.08 | 37.12 | 0.00 | 1.04 | 1.04 | 0.3258 | 0.3794 |

Each run comprised 2,500 candidates (2,450 for OMatG). For CryWeave, SUN and MSUN are five-panel means, with the between-panel s.d. shown for their sum. The other CryWeave metrics refer to the first panel. S, strictly stable; MS, metastable; SUN and MSUN, strictly stable and metastable candidates that are also unique and novel. †Relaxation RMSD excludes one case of cell divergence with ORB.

We next asked which part of the template produces this yield. Three models were trained for 200,000 steps with increasing amounts of information and evaluated on the same 2,500 templates drawn from the MP20 test split (Fig. 3b). The first received only the Hall numbers and Wyckoff positions, and its SUN + MSUN yield was 19.32%. The second also received the edges and their multiplicities, but not the translations. Its yield was 24.40%. The third received the complete periodic graph and reached 30.36%. This value differs from the 33.40% in Table 2, which comes from a model trained for longer (Supplementary Note B). The yield thus rose with each layer of information, from symmetry to neighbours and then to neighbours tied to specific periodic images. The fraction of stable or metastable candidates rose in the same order, from 40.08% to 53.52% and 74.00% (Supplementary Table 2).

The same trend holds template by template. Compared with the symmetry-only model, the full model gave the lower energy above hull for 73.6% of the 2,340 templates with valid candidates from both (Fig. 3c). Compared with the model trained without translations, it did so for 67.8% of 2,382 templates. Symmetry describes how sites repeat but not which of them are bonded. An edge without its translation identifies a neighbour but not the direction or distance at which it lies. The gain therefore comes from the complete periodic graph, in which every bond is tied to a specific periodic image. This is the information that symSLICES preserves under symmetry compression and that space groups and Wyckoff positions do not contain.

The trained model relies strongly on this information. With the weights unchanged, masking the whole graph at inference lowered the yield from 30.36% to 12.92%. Masking only the translations lowered it to 6.12%, and validity fell from 97.24% to 57.40% (Supplementary Table 2). For the 1,408 templates with valid candidates under both conditions, the full graph gave the lower-energy candidate in 86.6% of cases (Fig. 3c). During training, the model met inputs without a graph but never edges without translations. This test therefore measures how strongly the model relies on the translations, whereas the independently trained models measure how much the translations add.

CryWeave uses its template as a guide rather than a rigid constraint. Of the 867 SUN or MSUN structures generated in the first panel, 561 (64.7%) matched the input periodic graph immediately after generation. After relaxation, 419 (48.3%) matched it (Fig. 3d, Supplementary Table 3 and Supplementary Fig. 1). About half of the successful candidates therefore kept the network of their template. The other half settled into different networks that are also stable or metastable. A single template can also give rise to several distinct crystals. We drew eight samples for each of 256 held-out templates from the 200,000-step model. At least one valid, novel candidate within 0.1 eV per atom of the convex hull was found for 180 templates, compared with 73 after one sample. Each template produced on average 2.23 distinct structures that met this criterion (Supplementary Note D). A template thus serves as a starting point for exploration rather than a mould to be filled with new elements.

Topology templates are not tied to CryWeave. To test them on a generator built on different principles, we turned to Chemeleon2. This latent diffusion model denoises in the latent space of a pretrained autoencoder rather than directly on atoms and lattices[33]. We supplied its denoiser with the same site and edge information and left the autoencoder unchanged. We followed the evaluation protocol of the Chemeleon2 study[33], which scores structures as generated, without geometry optimisation. The fraction of metastable, unique and novel structures (mSUN) rose from 7.76% for the baseline before reinforcement learning to 15.52% with templates (Methods). Template information thus doubled the yield of a model with an entirely different generative space.

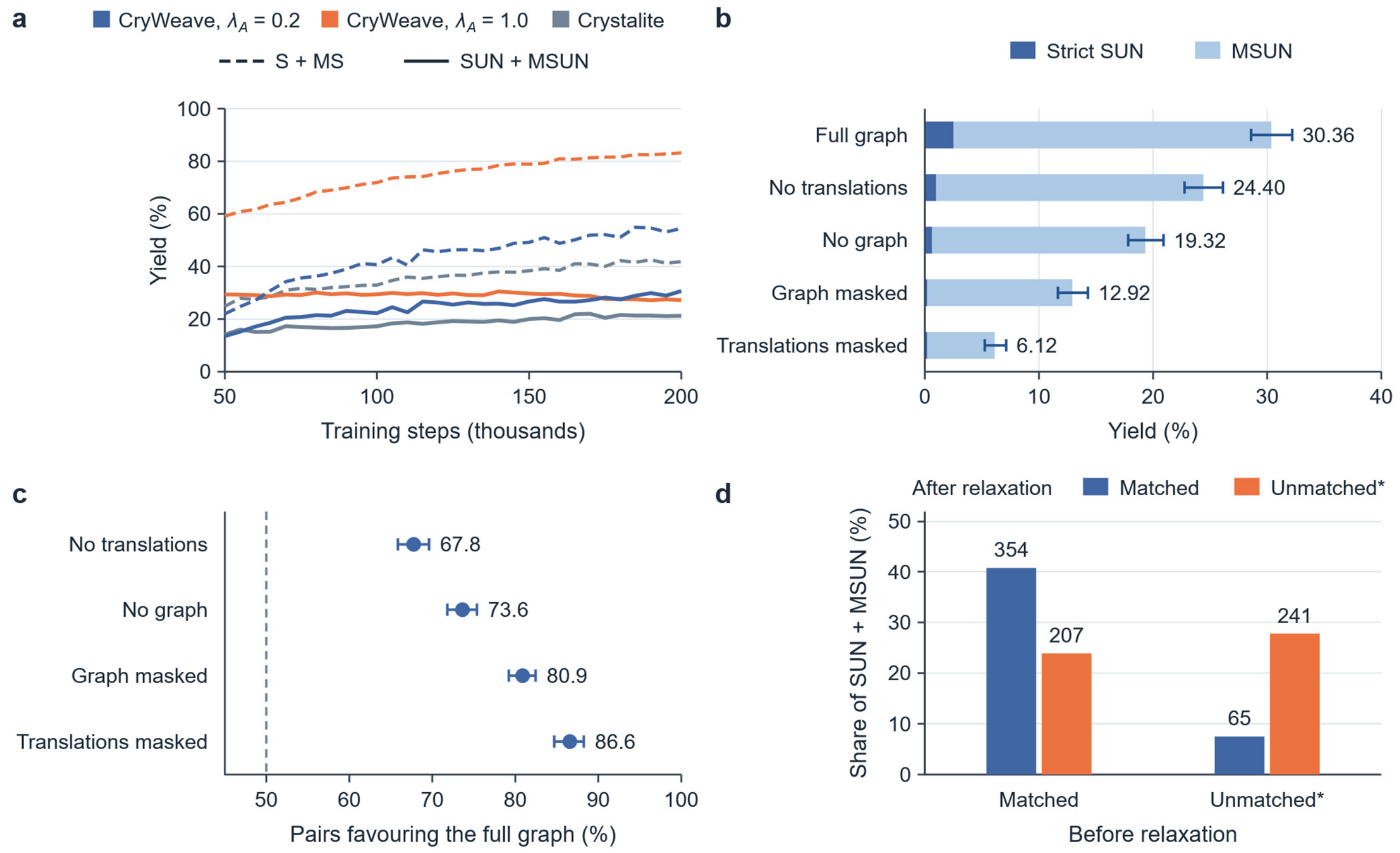

**Fig. 3 | Periodic connectivity raises the yield of stable or metastable, unique and novel crystals.** a, Fraction of stable or metastable candidates (S + MS, dashed lines) and combined SUN + MSUN yield (solid lines) during training, for CryWeave with element loss weights $\lambda_A$ of 0.2 (blue) and 1.0 (orange) and for Crystalite trained from scratch (grey). Each checkpoint was evaluated on 2,500 candidates. b, SUN (dark blue) and MSUN (light blue) yields on 2,500 templates from the MP20 test split. Two controls were trained without translations or without the graph. Two further controls mask the graph or the translations at inference. Labels give the combined yield (%). c, Fraction of templates for which the full graph gives the candidate with the lower energy above hull, among the templates that yield valid candidates under both conditions. The dashed line marks 50%. Error bars in b and c are 95% Wilson confidence intervals[66], and all models in b and c were trained for 200,000 steps. d, SUN or MSUN candidates from the 350,000-step model (n = 867), grouped by whether their periodic graph matches the template before relaxation (horizontal axis) and after relaxation (blue, matched; orange, unmatched). *Includes one candidate whose match could not be determined.

## Inverse design of crystals through template selection

The coordination network of a crystal helps to set its properties. It defines the paths along which orbitals on neighbouring atoms can couple[40], and it determines how an applied strain is shared among bond lengths and bond angles[41]. When short-range interactions dominate, the network fixes which sites interact and through which periodic images. The elements and the geometry set how strongly they interact. New crystals built on the network of a known one might therefore share part of its behaviour, even when their compositions differ.

This picture suggests two ways to reach a target property. We can select templates from crystals with properties close to the target or fine-tune the model for that property. Selection lies between two established routes to new crystals. Like element substitution, it starts from a framework that is known to be realisable[42]. Like de novo generation, it leaves the elements, bond lengths and lattice free. We tested selection and fine-tuning for two targets, a bandgap of 3 eV and a bulk modulus of 200 GPa.

We first applied template selection to CryWeave, which was trained without property labels and received no numerical target. For each property, we compared random and near-target templates from the training set (Methods). With near-target templates, 30 of 307 candidates (9.77%) had a predicted bandgap between 2.55 and 3.45 eV and were also SUN or MSUN. We refer to this fraction as the joint yield. For the bulk-modulus target, 67 of 300 candidates (22.33%) had a predicted bulk modulus between 160 and 240 GPa and were SUN or MSUN (Fig. 4a and Supplementary Table 4). With random templates, the joint yields were 5/307 (1.63%) for bandgap and 16/300 (5.33%) for bulk modulus. For comparison, we fine-tuned MatterGen[8], trained on the same data, on each property without templates. It reached joint yields of 4.00% and 10.00%, respectively, averaged over four fine-tuning checkpoints. Choosing the network was thus enough to steer a model that had never seen property labels.

MatterGen allows both approaches to be tested in one model, because it also supports fine-tuning on a numerical property target[8]. We added the topology template to the atom features of its denoiser and refer to this model as MatterGen-T (Methods). Near-target and random templates can then be compared with the same weights, both before and after fine-tuning. Before fine-tuning, near-target templates raised the fraction of candidates within the target range from 5.0% to 18.6% for bandgap and from 17.3% to 41.7% for bulk modulus. The joint yield rose from 0.67% to 4.56% and from 4.00% to 11.33%, respectively (Fig. 4a). Template selection thus also works in a generator with a different architecture.

Selection and fine-tuning can also be combined. We fine-tuned MatterGen-T separately for each property and compared the two template groups at four checkpoints. In MatterGen-T, fine-tuning with random templates gave average joint yields of 2.50% for bandgap and 8.42% for bulk modulus. With near-target templates, the same fine-tuned models reached 6.43% and 16.67%, the highest among the four combinations of template choice and fine-tuning. At every checkpoint and for both properties, near-target templates gave higher joint yields than random templates and than MatterGen fine-tuned without templates (Fig. 4b,c). The choice of network and the training of the model thus act as two separate controls, and they work best together.

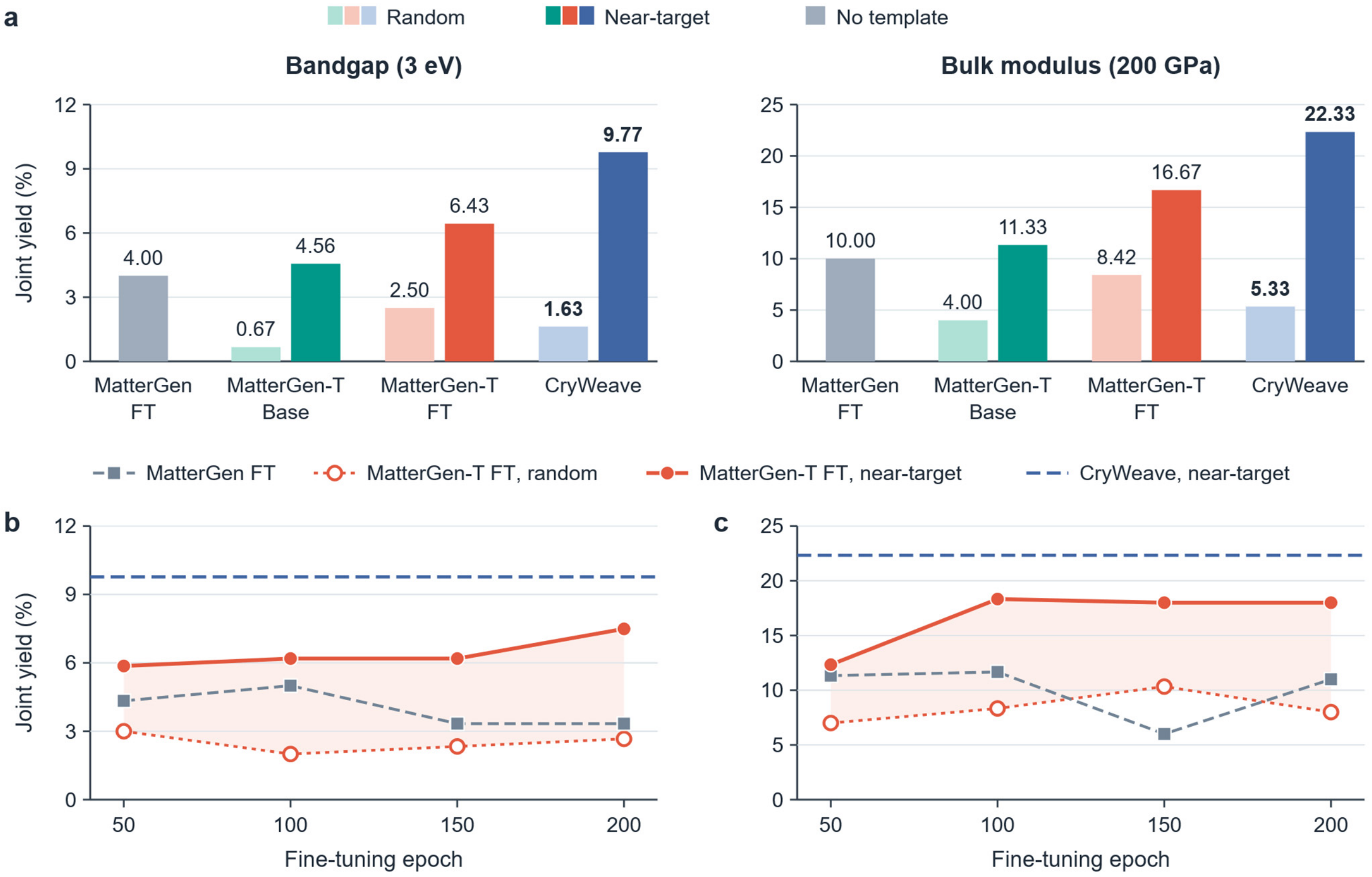

**Fig. 4 | Property control by template selection.** a, Joint yield, the fraction of all attempts that hit the property target and qualify as SUN or MSUN, for a bandgap of 3 eV (left) and a bulk modulus of 200 GPa (right). CryWeave used random and near-target templates without property fine-tuning or a numerical target (307 attempts per group for bandgap and 300 for bulk modulus). MatterGen-T is MatterGen conditioned on the topology template. Random and near-target templates are compared with the same weights, before property fine-tuning (base, epoch-675 checkpoint) and after it (FT, mean over epochs 50, 100, 150 and 200). MatterGen-T used 307 near-target bandgap templates per checkpoint and 300 templates in each other group. MatterGen FT is MatterGen fine-tuned on the property without templates. b,c, Joint yield at each fine-tuning checkpoint for bandgap (b) and bulk modulus (c). The shaded area marks the gain of near-target over random templates at the same weights, and the dashed horizontal line shows CryWeave with near-target templates. Hits are predicted bandgaps of 2.55–3.45 eV or bulk moduli of 160–240 GPa. FT, property fine-tuning.

## Discussion

How to build periodicity and symmetry into crystal representations is an important question in inverse materials design[1]. Both govern the connections between atoms as well as the atomic positions. In SLICES, we exploited translational periodicity to encode an infinite coordination network as a finite graph with lattice translations on its edges[15]. In symSLICES, we take this reduction a step further by eliminating symmetry-related redundancy while preserving the full topology of the periodic network.

Crystallographic symmetry thus serves both as a structural property to be encoded and as a mathematical principle for organising the encoding itself.

The same coordination network can accommodate different chemical compositions and geometries[23,25]. Crystal generation can therefore be viewed as two closely related problems, choosing which network to build on and determining which crystal to build on it. An edge marks a coordination contact rather than a bond type, so this view covers ionic, covalent and metallic crystals alike. It applies most directly to ordered crystals with a single connected network, which make up 97.4% of the MP20 test set. Our results show that the choice of network can steer the properties of generated crystals even when the model weights are held fixed. Established structure–property relationships can thus continue to guide materials design after training is complete. Crystal databases, in turn, become libraries of coordination networks that can be shared across generative models.

Crystals also place their own demands on the generative model. An atom can be coordinated to several periodic images of the same neighbouring site, whereas each attention head in a Transformer assigns a single weight to an ordered pair of sites[30]. TEM resolves this mismatch by allowing all such contacts to contribute to that weight. Even when the model was given the symmetry, the neighbours and the number of contacts, specifying the lattice translation of each contact further increased the yield. The information that makes symSLICES lossless thus also proves valuable for generation. The improvements obtained with Chemeleon2[33] and MatterGen[8] show that this benefit extends across generative architectures.

More broadly, our findings illustrate a reciprocal relationship between materials science and artificial intelligence. Crystallographic symmetry provides a mathematical basis for the lossless compression of periodic connectivity, while the multiple periodic contacts between a pair of sites led us to extend self-attention with TEM. As generative architectures evolve, representations grounded in the physical principles of materials can continue to provide a common foundation for different learning algorithms. Machine learning is changing how materials are designed. The physics of materials can, in turn, shape how learning models are designed.

# Methods

## Periodic connectivity in symSLICES

We represent a crystal by a periodic graph whose nodes are atomic sites in a reference cell and whose edges connect neighbouring sites[10,15,43]. A directed edge $(i, j, s)$ joins site $i$ in the reference cell to the image of site $j$ translated by the integer lattice vector $s$. If $f_i$ and $f_j$ are the fractional coordinates of the two sites, their displacement in the lattice basis is $f_j + s - f_i$. Two edges with the same endpoints but different translations consequently identify distinct neighbours.

We construct the graph in the standardised primitive cell, using the effective-coordination-number algorithm in pymatgen (EconNN) to identify neighbours[44–46]. EconNN weights each neighbour by its distance relative to the other neighbours of the same site. The symSLICES encoder uses the default EconNN settings (a search radius of 10 Å and a weight threshold of 0.2), with no filtering by oxidation state or weighting by ionic radii. An edge therefore records a coordination contact and does not distinguish ionic, covalent and metallic bonds. For brevity, we describe two sites joined by an edge as bonded. To encode symmetry-equivalent sites once, we use spglib with a tolerance of 0.001 Å to determine the Hall number, Wyckoff positions and space-group operations[34,35]. For each occupied orbit, we store a representative site, its element, Wyckoff letter, primitive-cell multiplicity and orbit index. Separate occurrences of the same Wyckoff type receive distinct orbit indices.

We likewise store one representative per directed edge orbit, specifying the two endpoint orbits and the operation that places the second endpoint in the required periodic image[47]. This operation consists of a space-group operation from the list for the specified Hall number followed by an integer translation (Supplementary Note A). Applying each space-group operation to both endpoints recovers the full orbit of the edge. For an operation with rotation $R$, let $n_i$ and $n_j$ be the integer vectors subtracted from the transformed endpoints to bring them back into the reference cell. The edge translation in the new cell images is then $s' = Rs + n_j - n_i$. During expansion, we merge the reverse records $(i, j, s)$ and $(j, i, -s)$ into one undirected connection and retain edges to distinct images separately.

Removing the element labels yields an element-free template $T$ comprising the site count, Hall number, occupied Wyckoff orbits, site-to-orbit assignments and translation-labelled periodic edges. The source coordinates and lattice determine the template during graph construction and, together with the elements, supply the targets during training. In de novo sampling, only $T$ is supplied and the model generates the elements, coordinates and lattice jointly.

## Topology-conditioned denoising network

CryWeave represents the crystal state by the element vectors $A$, fractional coordinates $F$ and six lattice variables $L$. For $A$, we use Crystalite’s fixed 16-dimensional principal-component representation of subatomic descriptors for elements with atomic numbers 1–94[27]. After denoising, we assign each site the element whose descriptor has the largest dot product with its predicted vector. The six lattice variables encode a lower-triangular cell matrix, with its three diagonal entries represented in log space.

The denoiser is a 14-layer diffusion Transformer[31] of width 512 with 16 attention heads per layer, one token per atomic site and one shared lattice token. Each site token receives embeddings of the Hall number, Wyckoff letter and primitive-cell multiplicity, and a separate projection supplies the Hall number to the lattice token. Each periodic edge is stored at one endpoint, where we encode the index of the other site together with the edge translation. Supplementary Table 5 lists the size limits used for MP20.

## Topology enhancement module

We replace Crystalite’s geometry enhancement module with a topology enhancement module (TEM) that biases attention using the input periodic graph. For an ordered site pair $(i, j)$, let $E_{ij}$ denote the multiset of translations from $i$ to images of $j$ and let $m_{ij}$ be its size. When an edge between distinct sites is read in reverse, we exchange its endpoints and negate its translation. We sum the embeddings of the translations in $E_{ij}$, add a separately learned embedding of $m_{ij}$ and pass the result through a feed-forward network with a 128-dimensional hidden layer and a SiLU activation to obtain the pair feature $t_{ij}$.

$$t_{ij} = \mathbf{1}_{m_{ij}>0} f_{\text{pair}} \left( \sum_{s \in E_{ij}} \text{Embed}(s) + \text{Embed}(m_{ij}) \right), \tag{4}$$

The sum in Equation (4) is independent of edge order, and the indicator sets the feature to zero for a site pair with no edge. The translation embedding covers the 125 vectors in $[-2, 2]^3$ and has a separate empty category, so an edge within the reference cell retains a valid label.

Each layer projects the pair feature to a separate topology bias for each attention head. A second bias depends on whether $i$ and $j$ are distinct sites in the same occupied orbit. For head $h$ in layer $\ell$, Equation (5) adds the two biases to the scaled query–key dot product before normalising over target sites $j$[28,30].

$$\alpha_{ij}^{(\ell,h)} = \text{softmax}_j \left( \frac{Q_i^{(\ell,h)} K_j^{(\ell,h)\top}}{\sqrt{d_h}} + b_{ij,\text{topo}}^{(\ell,h)} + b_{ij,\text{orbit}}^{(\ell,h)} \right). \tag{5}$$

Here $Q$ and $K$ are the query and key vectors, $d_h$ is the head dimension and the two bias terms encode connectivity and shared orbit membership. The 350,000-step de novo model applies both biases directly at every layer, with a conditioning strength of 1.0 at all noise levels. The full 200,000-step ablation model also uses a head-specific bias obtained by passing the pair feature and same-orbit indicator through a layer-specific feed-forward network (Supplementary Note B).

## Joint diffusion, training and sampling

For each training example, we draw a common noise level $\sigma$ and add independent Gaussian noise to the element, coordinate and lattice channels. We draw $\log \sigma$ from a normal distribution with mean −1.2 and standard deviation 1.2, clip $\sigma$ to [0.002, 80] and use a data scale of 0.3 for all three channels. The network receives the noisy state, $\sigma$ and the fixed template $T$ and estimates the clean state using EDM preconditioning[48]. We add noise and update the fractional coordinates in unwrapped space, so a site can cross a cell boundary along a continuous trajectory. The coordinate encoder combines Fourier features of coordinates wrapped into the unit cell with a feed-forward embedding of the scaled, unwrapped coordinates. We compute the coordinate loss in unwrapped space and wrap the final sampled coordinates into the cell.

We minimise the weighted sum of the three channel losses given in Equation (6).

$$\mathcal{L} = \lambda_A \mathcal{L}_A + \lambda_F \mathcal{L}_F + \lambda_L \mathcal{L}_L. \tag{6}$$

Each channel uses the EDM noise-dependent weight on squared error. For elements and coordinates, we sum over valid sites and feature components and divide by the total number of valid sites in the batch. For the lattice, we average over the six components and the crystals in the batch. The element, coordinate and lattice weights are (0.2, 50, 5) for the 350,000-step de novo model and (1, 50, 5) for the full 200,000-step ablation model.

We train the de novo model from random initialisation on 27,135 MP20 training structures, with 9,045 structures for validation. The official MP20 training split contained 27,138 structures and served as the template pool for evaluation. During preprocessing, three structures had lattice translations that could not be encoded for de novo training. The geometry-decoding dataset excluded only one of the three, leaving 27,137 structures for fine-tuning. We use AdamW[49] with batches of 128 crystals, so that 200,000 and 350,000 updates correspond to about 940 and 1,650 passes over the training set. The learning rate rises linearly to $10^{-4}$ over 1,000 updates and then follows cosine decay. Weight decay is zero, the gradient norm is clipped at 1 and the exponential moving average (EMA) of the weights has decay 0.9999. During training, we independently mask the symmetry information (Hall number and Wyckoff positions) and the periodic graph, each with probability 0.1. When a random translation applied during training moves sites across cell boundaries, we update the translation of each edge by the difference between the image shifts of its endpoints.

To generate a crystal, we hold $T$ fixed, initialise all three channels with Gaussian noise and update them jointly with the second-order EDM sampler[48]. For the main de novo evaluation, we use the 350,000-step EMA weights, 150 denoising steps, $\rho = 7$ and zero churn. The anti-annealing parameters are 0 for elements and 10 for both coordinates and lattice.

## Conditional decoding of crystal geometry

For geometry decoding, the input specifies the element at every site and the translation-labelled periodic graph, and the decoder predicts the coordinates and lattice. We initialise the backbone from the Crystalite composition-conditioned checkpoint trained for 1.4 million steps[27], reinitialise the first layer of the element input projection and the element output head for the 16-dimensional encoding, and fine-tune on 27,137 MP20 training structures for 150,000 steps. We generate one structure in 400 denoising steps for each of the 9,045 inputs in the MP20 test set. Of these inputs, 9,005 include symmetry information and 40 provide only the element at each site and the periodic graph.

Before relaxation, we compare each decoded structure with its reference using pymatgen StructureMatcher[45]. We allow volume rescaling, disable primitive-cell reduction and supercell matching, and set the relative lattice-length, site-displacement and angular tolerances to 0.3, 0.5 times the mean free length per atom and 10°, respectively. We also reconstruct the periodic graph with EconNN and test whether the elemental labels, translations and edge multiplicities agree with the input after site relabelling and reassignment of periodic images. Both recovery rates are computed over all 9,045 inputs, whereas the mean normalised root-mean-square displacement is averaged over the 8,446 geometrically matched structures.

## De novo generation and tests of periodic connectivity

We use the Crystalite split[27] of MP20, curated from the Materials Project[2,22]. MP20 contains structures that originate from the Inorganic Crystal Structure Database, have at most 20 atoms in the unit cell and lie less than 0.08 eV per atom above the convex hull[2]. The templates are thus taken from experimentally reported crystals that are stable or close to stability. For the main evaluation at 350,000 steps, each of the five panels contained 2,500 templates drawn with replacement from the 27,138 training structures. Each template was sampled twice, SUN + MSUN was averaged over the two runs of each panel, and we report the mean and sample standard deviation across panels. Values for other models are taken from the MP20 leaderboard of LeMat-GenBench, accessed on 23 November 2026[32]; we include only models that are described in a published methods paper and were not post-trained with reinforcement learning. Yields are ranked only among models whose code was publicly available at the time of writing. For Fig. 3a, we evaluate checkpoints every 5,000 steps between 50,000 and 200,000 training steps. At each checkpoint Crystalite generates 2,500 candidates unconditionally, and each CryWeave model uses 2,500 templates drawn from the training set. All three series use the same LeMat-GenBench validity criteria. All three series use MACE-MP-0b3 medium[50,51] for single-point energies.

On a separate panel of 2,500 templates drawn without replacement from the 9,045 MP20 test crystals, we evaluate the full model, mask all periodic edges or mask only their translation embeddings. At each of the 100,000- and 200,000-step checkpoints, the three inference conditions share the EMA weights, templates and sampling seeds. Masking the graph removes edge information from both the site-token and pair-attention pathways while keeping the symmetry information and same-orbit relations. Masking only translations sets the translation embeddings to zero while keeping the edge endpoints and their number. A separate control is trained and sampled without periodic graph conditioning and evaluated at the corresponding training steps using its own weights. In a second independent training control at 200,000 steps, translation embeddings are disabled during both training and sampling, preserving edge endpoints and multiplicities. For the energy comparison, we pair candidates by template and retain pairs for which the full model and the control both yield a valid structure. We report the fraction of these pairs with lower energy above hull under full conditioning and the median difference in energy above hull, calculated as control minus full.

For repeated sampling, we select 256 templates from the held-out panel and generate eight candidates per template with the 200,000-step model. We count the templates yielding at least one valid, novel candidate with $E_{\mathrm{hull}} \leq 0.1$ eV per atom after one draw and after eight draws. We deduplicate qualifying pre-relaxed structures within each template using the geometry-decoding match tolerances and report the mean number of distinct candidates over all 256 templates.

## Stability, uniqueness, novelty and topology retention

Following LeMat-GenBench[32], we pre-relax the atomic positions and cell for 200 FIRE steps[52] using NequIP-OAM-L v0.1[37,38], in line with the NequIP-based protocol of Crystalite[27], and apply the chemical and structural validity checks. For each valid structure, we evaluate single-point energies with Orb-v3[53], MACE-MP-0b3 medium[50] and UMA[54] on the same pre-relaxed geometry. For each potential we subtract its reference hull energy at the candidate composition from its energy per atom and take the arithmetic mean of the three differences as $E_{\mathrm{hull}}$. We classify structures with $E_{\mathrm{hull}} \leq 0$ eV per atom as strictly stable and those with $0 < E_{\mathrm{hull}} \leq 0.1$ eV per atom as metastable.

We use StructureMatcher with primitive-cell reduction and volume scaling enabled, supercell matching disabled, and tolerances of 0.1 for relative lattice length, 0.3 for site displacement and 5° for lattice angles. A candidate is novel if its pre-relaxed structure has no match in the compatible_pbe subset of LeMat-Bulk[55]. We measure overall uniqueness within the batch, and deduplicate separately within the strictly stable and metastable intervals when computing their joint yields. Within each interval we count a novel structure only if it matches none of the earlier candidates in that interval, and divide the count by the total number of generation attempts to obtain SUN or MSUN. Because the two energy intervals are disjoint, SUN + MSUN is their combined yield.

To measure topology retention, we reconstruct periodic graphs from the generated structures before and after pre-relaxation using EconNN. With the lattice basis fixed, a structure retains the template if a relabelling of sites and a choice of periodic image for each site bring all edge translations and multiplicities into agreement, disregarding element labels. The retention rate is the number of confirmed matches divided by all attempts, so failed or inconclusive comparisons count as non-matches. For the before-and-after comparison among SUN or MSUN structures, we tabulate the four match outcomes within the 867 qualifying candidates from the first panel of the main evaluation at 350,000 steps. We repeat the comparison with a 0.03 Å neighbour-distance tolerance as a sensitivity analysis (Supplementary Note C).

## Template conditioning of Chemeleon2

To test transfer to a latent diffusion model, we condition the diffusion Transformer of Chemeleon2[33] on the same site and edge information. We keep its pretrained variational autoencoder frozen and train the latent denoiser from scratch for 40,000 steps to read the site features and the periodic-graph and orbit biases. We used AdamW[49] with a learning rate of $1 \times 10^{-4}$ and a batch size of 256. We sampled from the EMA checkpoint with a classifier-free guidance[56] scale of 1.0. For evaluation, we follow the original protocol[33], which scores structures as generated, without geometry optimisation, and counts unique and novel structures with an energy above hull below 0.1 eV per atom as mSUN. The baseline is the released 530,000-step checkpoint before reinforcement learning. The template-conditioned denoiser thus received less than a tenth of the training steps of the baseline. Of the first 2,500 candidates in a pool of 10,000 generated with this checkpoint, 194 (7.76%) qualified as mSUN. The template-conditioned model produced 388 mSUN structures in 2,500 attempts (15.52%).

## Property conditioning and evaluation

MatterGen-T is a topology-conditioned version of MatterGen[8]. Its GemNet[57] denoiser incorporates site symmetry and periodic connectivity into the atom features. For each edge in the geometric neighbour graph, the denoiser uses the template to identify connections between the two sites, their integer lattice translations and whether the sites belong to the same symmetry orbit. The model denoises unwrapped fractional coordinates and uses wrapped coordinates to construct the neighbour graph. During property-specific fine-tuning, a learned embedding of the numerical target conditions the atom features at the input to each GemNet interaction block.

For Fig. 4, we evaluate MP20-trained MatterGen and MatterGen-T at epochs 50, 100, 150 and 200 of property fine-tuning. MatterGen without templates serves as the reference for property fine-tuning alone. We evaluate the epoch-675 MatterGen-T checkpoint before property fine-tuning and use it to initialise both property-specific fine-tuning runs. We used Adam with a learning rate of $1 \times 10^{-4}$ for base training and $5 \times 10^{-6}$ for property fine-tuning. Both stages used an effective batch size of 512 (16 microbatches of 32). The classifier-free guidance scale at sampling was 0.0 for the base model and 2.0 for the fine-tuned models. Each MatterGen-T checkpoint uses the same 307 near-target bandgap templates as CryWeave and generates 300 candidates in each other condition. Random templates are drawn from the training pool. Near-target templates have source bandgaps of 2.9–3.1 eV or source bulk moduli of 180–220 GPa. The 307 templates comprise all eligible training templates in this bandgap window. For each fine-tuned model, we average the four checkpoint yields separately for each template condition. For CryWeave, we use the 200,000-step checkpoint without property fine-tuning or a numerical property input. We evaluate 307 training-set templates with source bandgaps of 2.9–3.1 eV and 300 with source bulk moduli of 180–220 GPa, alongside equally sized random samples from the training pool, using 150 denoising steps and zero churn (Supplementary Table 4). Across models, a hit requires a predicted bandgap of 2.55–3.45 eV or a bulk modulus of 160–240 GPa. Joint yield is the number of hits qualifying as SUN or MSUN divided by all attempts in that condition.

We predict the bandgap of each pre-relaxed structure with the ALIGNN model trained on Materials Project PBE bandgaps (mp_gappbe_alignn[58]). For bulk modulus, we use TorchSim[59] to obtain the elastic tensor of each pre-relaxed structure from NequIP-OAM-L stress predictions[37,38] and calculate the Voigt–Reuss–Hill bulk modulus[60], retaining predictions with bulk moduli of 0.5–500 GPa, shear moduli of 0.5–600 GPa and Poisson ratios between −1 and 0.5. Missing or invalid property predictions count as misses.

# Data availability

Crystal structures were taken from the MP20 dataset[2,22] using the data splits reported for Crystalite[27].

# Code availability

We used custom Python code to encode periodic crystal graphs as symSLICES strings and PyTorch 2.8.0+cu128[61] to train CryWeave and generate crystal structures. We used pymatgen[45] for crystal structure analysis and spglib 2.6.0[34] for symmetry analysis. Generated structures were pre-relaxed with NequIP[37,38] and evaluated using LeMat-GenBench 0.1.0[32]. We used pymatgen 2024.11.13 in the Crystalite environment and 2025.10.7 in the LeMat evaluation environment. The code, analysis scripts and sampling seeds will be made publicly available upon journal publication.

## Acknowledgements

H.X. acknowledges support from the National Natural Science Foundation of China (Grant No. 22203066) and the Young Elite Scientists Sponsorship Program by the China Association for Science and Technology (Grant No. 2020QNRC001). Y.C. acknowledges support from the National Key Research and Development Program (Grant No. 2024YFA1209801), the National Natural Science Foundation of China (Grant No. 12302140), the China Postdoctoral Science Foundation (Grant Nos. 2023M732794 and 2025T180517) and the Scientific Research Program of Shaanxi Province (Grant No. 2023JC-XJ-02). L.W. acknowledges support from the National Natural Science Foundation of China (Grant Nos. 12525403 and 12550404), the National Key Projects for Research and Development of China (Grant No. 2022YFA1204700), the Natural Science Foundation of Jiangsu Province (Grant Nos. BK20253027 and BK20233001) and the HFNL Self-Deployed Project (ZB2025020200). S.S. acknowledges support from the National Science and Technology Major Project (Grant No. 2025ZD0618801) and the National Natural Science Foundation of China (Grant Nos. 92472207, 52472223 and 52372208).

## Author contributions

H.X. proposed symSLICES. R.Y. designed the topology-guided generation framework and developed CryWeave and the crystal structure decoder. R.Y. performed the computational experiments, analysed the results and wrote the manuscript with guidance from H.X. H.X., L.W. and S.S. contributed to the design of the study and supervised the project. X.D. and Y.K. assisted with the analysis of the results. Y.C. and X.C. contributed to the interpretation of the results. L.W., S.S., Y.C., X.D., Y.K. and X.C. contributed to the discussion and revision.

## Competing interests

The authors declare no competing interests.

# Supplementary Information

## Supplementary Note A | Representative edge encoding and expansion of edge orbits

In Fig. 1, the occupied orbits of Ru, Nd and Si have indices 0, 1 and 2, in the order in which they are recorded. H408 is the Hall number, and #2a and #2c after the elements record the Wyckoff multiplicities and letters. @a starts the outgoing-edge records for orbit a, and >b specifies the target orbit. Each subsequent pair of a G index and a translation string specifies a representative edge. The three characters of the translation string are read in the order of the primitive lattice basis. The symbols −, o and + denote −1, 0 and +1, respectively, as in SLICES[15], with an ASCII hyphen used for the minus sign in the string. symSLICES extends this alphabet to components from −5 to +5: n, m, l and k denote −2, −3, −4 and −5, and p, q, r and s denote +2, +3, +4 and +5. A translation with a component outside this range is written out as three signed integers in braces. Edges from one orbit to another can reach several periodic images of the target site. The final @2 carries no records, because all edges of Si are already listed under the Ru and Nd orbits.

Supplementary Table 1 lists the 16 operations for H408 in the order used by the symSLICES encoder. The code Gk denotes the kth operation in this list. The list is determined by the Hall number alone, so a given code denotes the same operation in every crystal with that Hall number. The rotation matrices are read row by row. For the same rotation, the operations are sorted by the numerators and denominators of the reduced translation components. The two Nd–Si edges in Fig. 1 share G16 and differ only in the integer translation applied afterwards.

Let $G$ be the space group of the crystal. Given a directed representative edge $e = (v_a, \gamma v_b)$, where $v_a$ and $v_b$ are the representative sites of the two orbits and $\gamma \in G$ is the relative operation, denote the stabilisers of its two representative sites by $S_a$ and $S_b$. If another relative operation $\gamma'$ describes the same directed edge orbit, there is an $h \in G$ that maps both endpoints simultaneously. Since $h$ fixes the starting representative site, $h \in S_a$. At the target endpoint, $h\gamma v_b = \gamma' v_b$, so $(\gamma')^{-1} h\gamma \in S_b$. This gives $\gamma' \in S_a \gamma S_b$. Conversely, if $\gamma' = h\gamma k$ with $h \in S_a$ and $k \in S_b$, then $h$ maps the first edge onto the second. Thus, the same directed edge orbit is described exactly by this double coset. Reversing the edge and mapping the new starting site back to its representative gives $(v_b, \gamma^{-1} v_a)$. In an undirected graph, the two directions are treated as the same connection.

The group action partitions the closed edge set into disjoint orbits. Each representative's orbit lies within the original edge set, and every edge in the original set belongs to the orbit of its representative.

The union of the expanded orbits is therefore the original edge set, provided that the neighbour rule gives an edge set closed under the space group and that every edge orbit has a representative. For a given standardised primitive cell, the SLICES string recovered from symSLICES and the SLICES string obtained directly from the structure thus describe the same periodic graph, up to the numbering of the sites and the choice of the periodic image that represents each site. The same crystal can be written as several equivalent symSLICES strings, depending on the order of the sites and the choice of origin. A canonicalisation step selects a single string for each periodic graph whenever the graph fixes these choices uniquely. The equivalence concerns the periodic edge set only; the free Wyckoff parameters and the lattice metric can still vary.

Let the group operation in fractional coordinates be $x \mapsto Rx + t$. After transforming the two endpoints, we subtract $n_i$ and $n_j$, respectively, to wrap them into the primitive cell. The target image therefore has translation $Rs + n_j - n_i$ relative to the wrapped starting site. For example, if only the target endpoint crosses a cell face after a global translation and $n_j - n_i = (1,0,0)$, an intracell edge is recorded as (1,0,0). With a fixed lattice basis, reassigning site images changes only how the edges are recorded. Graph equivalence still requires preservation of the image connections and edge multiplicities for every edge.

The translations also fix how the network repeats in space. Consider a path in the periodic graph that starts on one site and ends on a periodic image of the same site. The displacement along an edge $(i, j, s)$ is $f_j + s - f_i$ in fractional coordinates, and following the edge backwards reverses its sign. When these displacements are added along the path, the atomic coordinates cancel and only the sum of the translations, $\Sigma s$, remains. The path therefore ends on the image of its starting site displaced by the integer lattice vector $\Sigma s$. This vector does not depend on the atomic positions, bond lengths or cell parameters. For a given choice of lattice vectors, it is also unchanged when a different periodic image is chosen to represent a site. The resulting integer shifts cancel along the path[10,11,47]. In Fig. 1c, the path from Si through Nd to the Si image below follows $e_5$ backwards and then $e_4$. Its translations add up to $-(0, 0, 0) + (0, 0, -1) = (0, 0, -1)$, which is one cell along $-c$.

## Supplementary Note B | Model variants and EDM configuration

Supplementary Table 5 lists the CryWeave backbone, training and sampling parameters. The 350,000-step model uses two direct bias branches. The full 200,000-step model additionally concatenates the same-orbit indicator $r_{ij}$ with the topology feature $t_{ij}$ and passes them through a feed-forward network in each layer to produce a joint bias for each head. This term is added before the softmax in Equation (5) in Methods and is defined as

$$b_{ij,\mathrm{unified}}^{(\ell,h)} = \mathrm{MLP}_{\ell}([t_{ij}, r_{ij}])_h.$$

EDM preconditioning[48]. Let $x_\sigma$ be the noisy state of one channel, $\sigma_{\mathrm{data}}$ its data scale and $F_\theta$ the network output given the scaled input, noise level and template. The denoised prediction for this channel and its coefficients are given by

$$D_\theta(x_\sigma, \sigma, T) = c_{\mathrm{skip}} x_\sigma + c_{\mathrm{out}} F_\theta, c_{\mathrm{skip}} = \frac{\sigma_{\mathrm{data}}^2}{\sigma^2 + \sigma_{\mathrm{data}}^2}, c_{\mathrm{out}} = \frac{\sigma \sigma_{\mathrm{data}}}{\sqrt{\sigma^2 + \sigma_{\mathrm{data}}^2}}.$$

The input scaling coefficient for the element and lattice channels is $c_{\mathrm{in}} = (\sigma^2 + \sigma_{\mathrm{data}}^2)^{-1/2}$. The continuous coordinate branch also uses this coefficient, while the periodic branch reads coordinates wrapped into the cell. For a sample at noise level $\sigma$, the weight on the squared error for a channel is

$$w(\sigma) = \frac{\sigma^2 + \sigma_{\mathrm{data}}^2}{(\sigma \sigma_{\mathrm{data}})^2}.$$

## Supplementary Note C | Periodic graph ablations and independent training results

Supplementary Table 2 evaluates the EMA weights at 200,000 steps. Masking the entire graph disables the periodic-edge pathways in both atom tokens and site-pair attention while retaining the symmetry information and same-orbit relations. Masking the translations sets only the translation embedding outputs to zero. One independent control omits the periodic graph from the start of training. A second retains the endpoints and multiplicities but omits the translation embeddings throughout training and sampling. All groups use churn = 0 and coordinate and lattice anti-annealing values of 10.

For Fig. 3c, candidates are paired by input template and generation index, and only pairs in which both candidates are valid are retained. The difference in energy above hull is defined as the control value minus the full-template value. The full-graph mask, translation mask and independently trained graph-free control contain 2,281, 1,408 and 2,340 pairs, respectively. For the control trained without translations, the full model has the lower energy above hull in 1,614 of 2,382 pairs (67.8%), with a median difference of 0.0182 eV per atom. In Fig. 3c, points show the fraction of pairs with lower energy above hull under full conditioning, and error bars show 95% Wilson confidence intervals.

Figure 3a compares the training trajectories. For the CryWeave series with an element loss weight of 0.2, the fraction of stable or metastable candidates rose overall between 50,000 and 200,000 steps, and SUN + MSUN rose from 13.52% to 30.64% although novelty declined. With an element loss weight of 1.0, the fraction of stable or metastable candidates also rose, but novelty declined more rapidly and the combined yield was about 28% at both ends of the interval. Stability alone is therefore an incomplete guide to checkpoint selection.

The $\lambda_A = 0.2$ curve in Fig. 3a comes from a separate training run that uses the two direct biases of the main 350,000-step model; it is not the run that produced the results in Table 2. At 50,000 and 300,000 steps, with 2,500 templates drawn with replacement from the training set, this run reached SUN + MSUN yields of 13.52% (338/2,500) and 31.04% (776/2,500), with novelties of 83.88% and 61.96%.

When the topology matching in Supplementary Table 3 was checked with a neighbour-distance tolerance of 0.03 Å, the number of confirmed matches after pre-relaxation among the 867 SUN + MSUN candidates increased from 419 under exact matching to 467.

The mean relaxation RMSD for CryWeave in Table 2 is calculated over 2,425 of the 2,426 relaxed candidates. One candidate was excluded because its cell diverged during relaxation with Orb-v3, which would otherwise dominate the mean.

## Supplementary Note D | Repeated sampling from the same topology template

With one sample per template from the 200,000-step model, 73 of the 256 held-out templates yielded at least one valid, novel candidate within 0.1 eV per atom of the convex hull. With eight samples per template, this number rose to 180. After deduplication within each template, the mean over all 256 templates was 2.23 distinct qualifying structures per template.

The 256 templates are a fixed subset of the 2,500 held-out templates used in the periodic-graph ablation, giving 2,048 generation attempts. Methods describes how qualifying candidates are counted and deduplicated.

| Index | Fractional coordinate transformation | Index | Fractional coordinate transformation |
| --- | --- | --- | --- |
| G1 | (−x+1/2, −y+1/2, −z) | G9 | (y, −x, −z) |
| G2 | (−x, −y, z) | G10 | (y+1/2, −x+1/2, z) |
| G3 | (−x+1/2, y+1/2, −z) | G11 | (y, x, −z) |
| G4 | (−x, y, z) | G12 | (y+1/2, x+1/2, z) |
| G5 | (−y, −x, −z) | G13 | (x+1/2, −y+1/2, −z) |
| G6 | (−y+1/2, −x+1/2, z) | G14 | (x, −y, z) |
| G7 | (−y, x, −z) | G15 | (x+1/2, y+1/2, −z) |
| G8 | (−y+1/2, x+1/2, z) | G16 | (x, y, z) |

**Supplementary Table 1 Symmetry operations for Hall number 408 (P4/nmm) in the primitive cell.**

| Condition | Valid | Strictly stable | Metastable | Unique | Novel | Topology retained | SUN | MSUN | SUN + MSUN |
|---|---|---|---|---|---|---|---|---|---|
| Full template | 97.24% | 8.04% | 65.96% | 96.00% | 48.68% | 57.96% | 2.52% | 27.84% | 30.36% |
| Graph masked | 93.12% | 1.76% | 25.20% | 92.84% | 73.84% | 16.00% | 0.20% | 12.72% | 12.92% |
| Translations masked | 57.40% | 0.40% | 9.56% | 57.24% | 51.44% | 2.08% | 0.20% | 5.92% | 6.12% |
| Trained without graph | 95.32% | 2.96% | 37.12% | 94.84% | 67.88% | 25.00% | 0.64% | 18.68% | 19.32% |
| Trained without translations | 96.48% | 4.72% | 48.80% | 95.92% | 61.32% | 38.08% | 1.00% | 23.40% | 24.40% |

**Supplementary Table 2 Inference-time masking and independent training controls at 200,000 steps.**

All groups are evaluated on the same 2,500 held-out MP20 templates. The first three groups share the 200,000-step EMA weights and sampling seeds. Each independently trained control uses its own weights. Topology retention counts confirmed matches to the input graph after pre-relaxation. SUN and MSUN count unique and novel candidates that are strictly stable or metastable, respectively, and the two classes do not overlap.

| Before pre-relaxation | After pre-relaxation | Attempts | SUN | MSUN | SUN + MSUN | Share of SUN + MSUN |
|---|---|---|---|---|---|---|
| Match | Match | 1,188 | 20 | 334 | 354 | 40.83% |
| Match | No match | 658 | 11 | 196 | 207 | 23.88% |
| No match | Match | 135 | 6 | 59 | 65 | 7.50% |
| No match | No match | 502 | 9 | 231 | 240 | 27.68% |
| At least one stage unresolved | | 17 | 0 | 1 | 1 | 0.12% |
| **Total** | | **2,500** | **46** | **821** | **867** | **100.00%** |

**Supplementary Table 3 Template connectivity before and after pre-relaxation in SUN and MSUN candidates.**

Results are from the first of the five panels in Table 2 (350,000 steps; 867/2,500, 34.68%). A match requires exact agreement with the input periodic graph. Percentages refer to all 867 SUN or MSUN candidates.

| Property | Target | Templates | Draws | Property hits | Hits qualifying as SUN or MSUN |
| --- | --- | --- | --- | --- | --- |
| Bandgap | 3 eV | Random | 307 | 14 | 5 (1.63%) |
| Bandgap | 3 eV | Near-target | 307 | 101 | 30 (9.77%) |
| Bulk modulus | 200 GPa | Random | 300 | 53 | 16 (5.33%) |
| Bulk modulus | 200 GPa | Near-target | 300 | 179 | 67 (22.33%) |

**Supplementary Table 4 CryWeave generation with random and near-target templates.**
The 200,000-step CryWeave checkpoint receives the template as its only conditioning input. Percentages are relative to all attempts for each property.

| Item | Setting |
| --- | --- |
| Diffusion Transformer | 14 layers, 16 attention heads per layer and a hidden dimension of 512. |
| Sites and periodic edges | Up to 20 sites per unit cell and up to 7 edges stored at each site; each edge is stored at one of its two endpoints, and padding entries are masked. |
| Translation encoding | 125 integer translations in $[-2, 2]^3$ and a separate empty category. |
| Training noise | $\log \sigma$ follows a normal distribution with mean −1.2 and standard deviation 1.2. We clip $\sigma$ to [0.002, 80]. All three channels use $\sigma_{\text{data}} = 0.3$. |
| Optimiser | AdamW[49] with batch size 128. The learning rate increases linearly to $10^{-4}$ over the first 1,000 steps, followed by cosine decay. Weight decay is 0, the gradient norm clipping threshold is 1 and the EMA decay rate is 0.9999. |
| Sampling for the main table | EMA weights at 350,000 steps, sampling batch size 128. The random seeds used to draw templates and generate structures will be released with the code. |
| Model size | The 350,000-step CryWeave model has 68,388,617 parameters. The Crystalite baseline in Fig. 3a has 67,638,601 parameters and was trained with a batch size of 128. |
| Hardware and runtime | On one NVIDIA GeForce RTX 5090, training CryWeave to 350,000 steps took 5 h 48 min. The generation job for the first panel of 2,500 candidates took 97 s, excluding relaxation and scoring. |
| Software | PyTorch 2.8.0+cu128[61], spglib 2.6.0[34] and LeMat-GenBench 0.1.0[32]. The Crystalite and LeMat evaluation environments used pymatgen 2024.11.13 and 2025.10.7[45], respectively. |

**Supplementary Table 5 CryWeave architecture, training and sampling settings.**

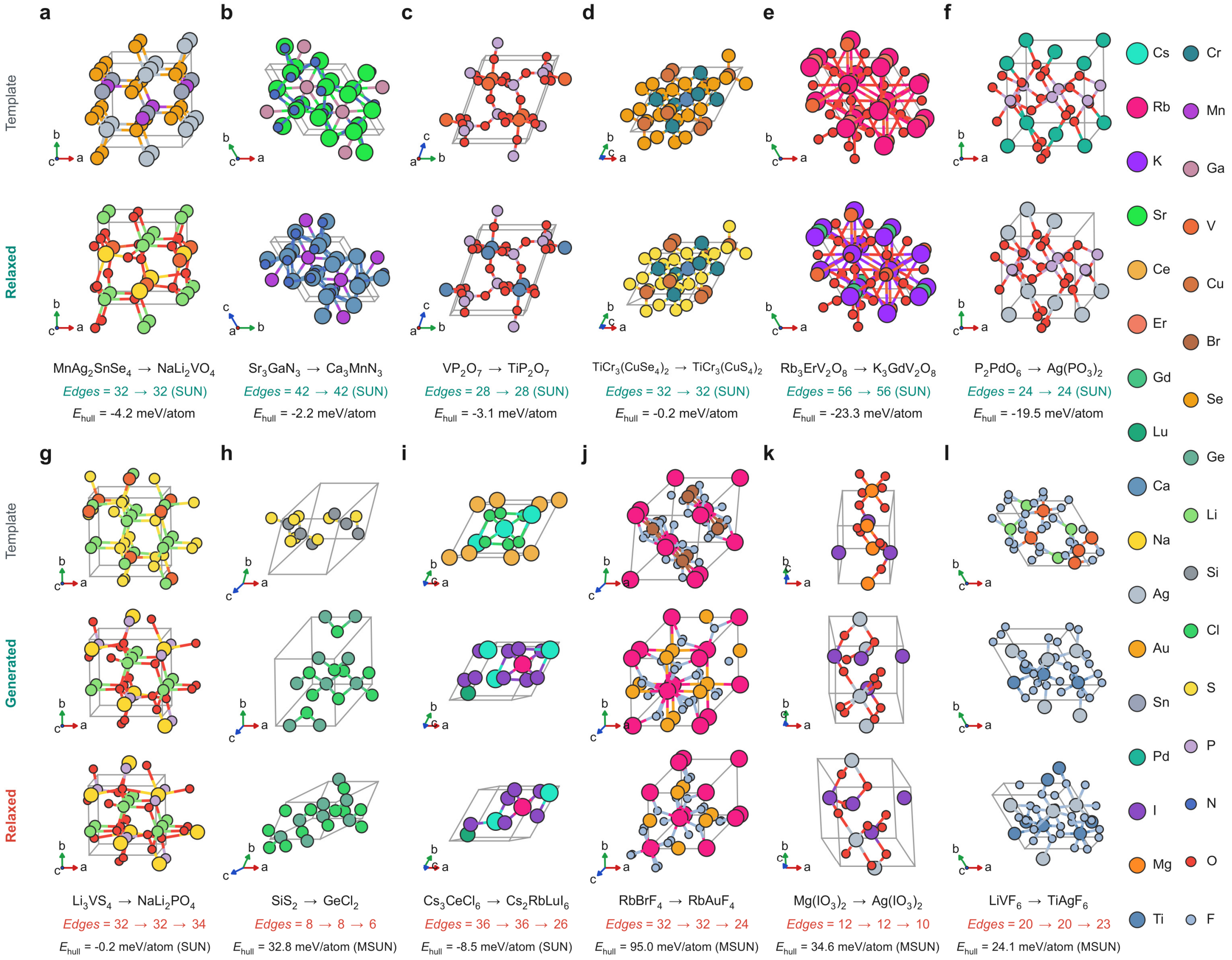

**Supplementary Fig. 1 Template connectivity in twelve generated crystals.**

All twelve generated crystals initially matched their template networks. Panels a–f show the source template and the relaxed candidate for six crystals that retained the match. Panels g–l show the template, generated candidate and relaxed candidate for six crystals that lost the match during NequIP relaxation[37,38]. Edge counts refer to the periodic graphs shown. Each panel gives the energy above hull in meV per atom and the SUN or MSUN classification.